\documentclass[10pt, conference, letterpaper]{IEEEtran}
\usepackage{graphicx}
\usepackage{amsmath}
\usepackage{amssymb}
\usepackage{bm}
\usepackage{amsthm}
\usepackage{amsfonts}
\usepackage{algorithm}
\usepackage{CJK}
\usepackage{array}
\usepackage{booktabs}
\usepackage{algpseudocode}
\algrenewcommand\algorithmicrequire{\textbf{Input:}}
\algrenewcommand\algorithmicensure{\textbf{Output:}}
\usepackage{mathrsfs}
\usepackage{enumitem}

\newtheorem{lemma}{Lemma}
\newtheorem{theorem}{Theorem}
\usepackage{stfloats}
\usepackage{etoolbox}

\usepackage[caption=false,font=footnotesize]{subfig}
\usepackage{silence}
\makeatletter
\patchcmd{\@makecaption}
  {\scshape}
  {}
  {}
  {}
\patchcmd{\@makecaption}
  {\\}
  {.\ }
  {}
  {}
\makeatother

\usepackage[english]{babel}
\addto\captionsenglish{%
}

\usepackage[colorlinks=true,linkcolor=blue,citecolor=blue,urlcolor=blue,]{hyperref}
\usepackage{url}

\usepackage[doipre={doi:~}]{uri}
\IEEEaftertitletext{\vspace{-5\baselineskip}}

\ifCLASSINFOpdf

\else

\fi

\allowdisplaybreaks[4]

\begin{document}

\title{
FedVLA: Resource-Aware Sparse Attention for VLA Inference over Distributed Networks
\vspace{-0.4em}}

\author{
    \IEEEauthorblockN{
      Gaochang Xie\IEEEauthorrefmark{1},
      Xiumei~Deng\IEEEauthorrefmark{2},
      Renchao~Xie\IEEEauthorrefmark{3}\IEEEauthorrefmark{1}\thanks{Corresponding author: Renchao Xie (e-mail: xxx@xxx.edu.cn).},
      Zehui~Xiong\IEEEauthorrefmark{4},
      Tao~Huang\IEEEauthorrefmark{3}\IEEEauthorrefmark{1}
    }
    \IEEEauthorblockA{\IEEEauthorrefmark{1}Purple Mountain Laboratories, Nanjing 211111, China}
    \IEEEauthorblockA{\IEEEauthorrefmark{2}Information Systems Technology and Design, Singapore University of Technology and Design, Singapore 487372}
    \IEEEauthorblockA{\IEEEauthorrefmark{3}State Key Laboratory of Networking and Switching Technology, \\
    Beijing University of Posts and Telecommunications, Beijing 100876, China}
    \IEEEauthorblockA{\IEEEauthorrefmark{4}School of Electronics, Electrical Engineering and Computer Science, Queen's University Belfast, Belfast, BT7 1NN, U.K.}
}

\maketitle

\begin{abstract}
The development of embodied intelligence is pushing vision-language-action (VLA) models from single-device execution toward distributed collaborative inference, where clients with heterogeneous local observations jointly support action decisions. Exchanging intermediate key-value (KV) representations provides a practical way to incorporate cross-client context during local attention without directly centralizing raw observations. However, full cross-client KV representation exchange is inefficient because useful cross-client context is receiver-dependent and action-relevant, while clients are constrained by heterogeneous communication, computation, and memory resources. To address these challenges, this paper proposes FedVLA, a resource-aware sparse attention method for VLA inference over distributed networks. We first introduce the sparse cross-client KV representation exchange process for distributed VLA inference. Based on this process, we model the communication, computation, and memory costs, and formulate a constrained sparse KV selection problem. Then, we develop error-guided sparse attention approximation and receiver-specific KV relevance modeling to identify receiver-relevant cross-client KV representations. Furthermore, we construct a redundancy-aware submodular utility and develop a heterogeneity-aware sparse KV projection algorithm to obtain resource-feasible KV exchange decisions. Finally, experiments with OpenVLA on LIBERO demonstrate that FedVLA improves attention output fidelity and resource efficiency, reduces latency, and preserves task success rate.
\end{abstract}


\IEEEpeerreviewmaketitle

\vspace{-3mm}
\section{Introduction}\label{introduction}
\vspace{-1mm}
Transformer architectures have achieved remarkable success in recent years and have become the backbone of modern foundation models~\cite{zhou2025comprehensive}. Beyond large language models (LLMs), the Transformer paradigm has been extended to vision-language-action (VLA) models, which integrate visual perception, language instruction understanding, and action generation within a unified Transformer-based framework~\cite{11495231,Jiang_2025_ICCV}. By enabling multimodal inference and action-oriented decision making, VLA models are viewed as a key foundation for agentic AI and embodied intelligence~\cite{williams2026litevla}.

In distributed inference scenarios, VLA models are expected to operate across multiple networked clients with heterogeneous local observations~\cite{vishwanathan2026characterizing,deng2026edgefm}. Autonomous vehicles, robots, roadside units, and industrial sensors often observe different parts of the physical environment and maintain multimodal information locally~\cite{10631032, 10528244}. Since reliable action generation may depend on information beyond a single local observation, distributed VLA inference naturally requires collaborative execution among multiple clients. Existing studies have explored collaborative inference for VLA models, such as model-hardware-aware partitioning to reduce inference overhead~\cite{zheng2026roboecc}. However, partitioning- or offloading-based schemes are not always suitable for VLA inference, since frequent cross-device execution may disrupt the continuity of sequential action generation~\cite{zheng2026rapid}. Meanwhile, uploading raw inputs to external devices or servers introduces substantial privacy risks~\cite{10935314}.

To support collaborative distributed VLA inference without exposing raw inputs, a promising approach is to exchange intermediate key-value (KV) representations among clients~\cite{10835069}. KV representations encode contextual information used in Transformer attention, allowing each client to incorporate cross-client information during local inference~\cite{shi2026kvcomm}. Existing KV-exchange-based attention mechanisms, such as federated attention (FedAttn)~\cite{deng2025federated}, show that intermediate representation exchange can support distributed Transformer inference while keeping raw observations decentralized. These approaches are naturally aligned with distributed VLA inference, where clients need to incorporate task-relevant cross-client context without directly centralizing local observations.

However, full cross-client KV representation exchange is inefficient for distributed VLA inference. First, VLA models usually contain many visual tokens, making full KV exchange communication-intensive~\cite{zhong2025survey}. Second, action generation is latency-sensitive, while full KV exchange increases receiver-side attention computation and KV cache consumption~\cite{luohe2024keep}. Third, distributed clients usually have heterogeneous communication, computation, and memory resources, which makes uniform full KV representation exchange difficult to sustain in resource-limited environments.

More importantly, distributed VLA inference naturally requires receiver-specific KV representation exchange~\cite{shi2026kvcomm,11177548}. Since clients may observe different visual scenes, receive different language instructions, and maintain different action/state histories, the usefulness of cross-client KV representations varies across receiver clients~\cite{zhang2025pure}. Full KV exchange ignores such relevance heterogeneity and forces each receiver client to process many weakly relevant cross-client representations. Therefore, the key problem is how to select receiver-specific cross-client KV representations under heterogeneous resource constraints, while preserving the attention output that would be obtained under full cross-client KV exchange.

In this paper, we propose FedVLA, a resource-aware distributed sparse attention method for VLA inference over distributed networks. FedVLA replaces full cross-client KV exchange with receiver-specific sparse KV representation exchange, where each sender client transmits only selected token-level KV representations to each receiver client. The design of FedVLA jointly considers receiver-side relevance heterogeneity and system-level resource heterogeneity. Specifically, FedVLA formulates sparse KV exchange as a constrained sparse KV selection problem, derives an attention approximation error bound, constructs receiver-specific KV relevance scores, incorporates redundancy-aware submodular utility, and develops a heterogeneity-aware sparse KV projection algorithm to obtain resource-feasible KV exchange decisions. The main contributions of this paper are as follows:
\begin{itemize}
    \item We identify the resource-aware sparse cross-client KV representation exchange problem for distributed VLA inference. We propose FedVLA to enable clients to collaborate by exchanging selected token-level KV representations while keeping raw inputs local.

    \item We model distributed VLA inference with receiver-specific sparse KV exchange and characterize the corresponding communication, computation, and memory costs. Based on this model, we formulate a constrained sparse KV selection problem that minimizes the attention output gap between sparse attention and full attention.
    
    \item We develop the core design of FedVLA. We derive an attention approximation error bound to characterize the output distortion caused by sparse KV exchange. This bound motivates receiver-specific KV relevance modeling, where receiver-specific relevance scores are incorporated into a submodular surrogate utility to capture redundancy among candidate KV representations. Furthermore, we design a heterogeneity-aware sparse KV projection algorithm to obtain feasible receiver-specific KV exchange decisions.

    \item We conduct evaluations with OpenVLA on LIBERO under heterogeneous distributed inference environments. The results demonstrate that FedVLA preserves task success comparable to full attention, while reducing attention output error, latency, and resource overhead compared with sparse KV exchange baselines.
\end{itemize}

\vspace{-0.5mm}
The rest of this paper is organized as follows. Section~\ref{pre} presents distributed VLA inference with sparse cross-client KV representation exchange. Section~\ref{system} formulates the resource-aware sparse KV selection problem. Section~\ref{fedvla} presents the design of FedVLA. Section~\ref{simulation} evaluates the performance of FedVLA. Section~\ref{related} reviews related work. Finally, Section~\ref{conclusion} concludes this paper.

\vspace{-1mm}
\section{Distributed VLA Inference with Sparse Cross-Client KV Representation Exchange}\label{pre}
\vspace{-1.5mm}
This section presents the distributed VLA inference framework and the sparse cross-client KV exchange process. We first introduce the distributed network architecture, then define local token and KV representations, and finally describe the receiver-specific sparse KV exchange process.

\vspace{-2mm}
\subsection{Distributed Network Architecture for VLA Inference} 
\begin{figure}[t!] 
\centering 
\includegraphics[width=\linewidth]{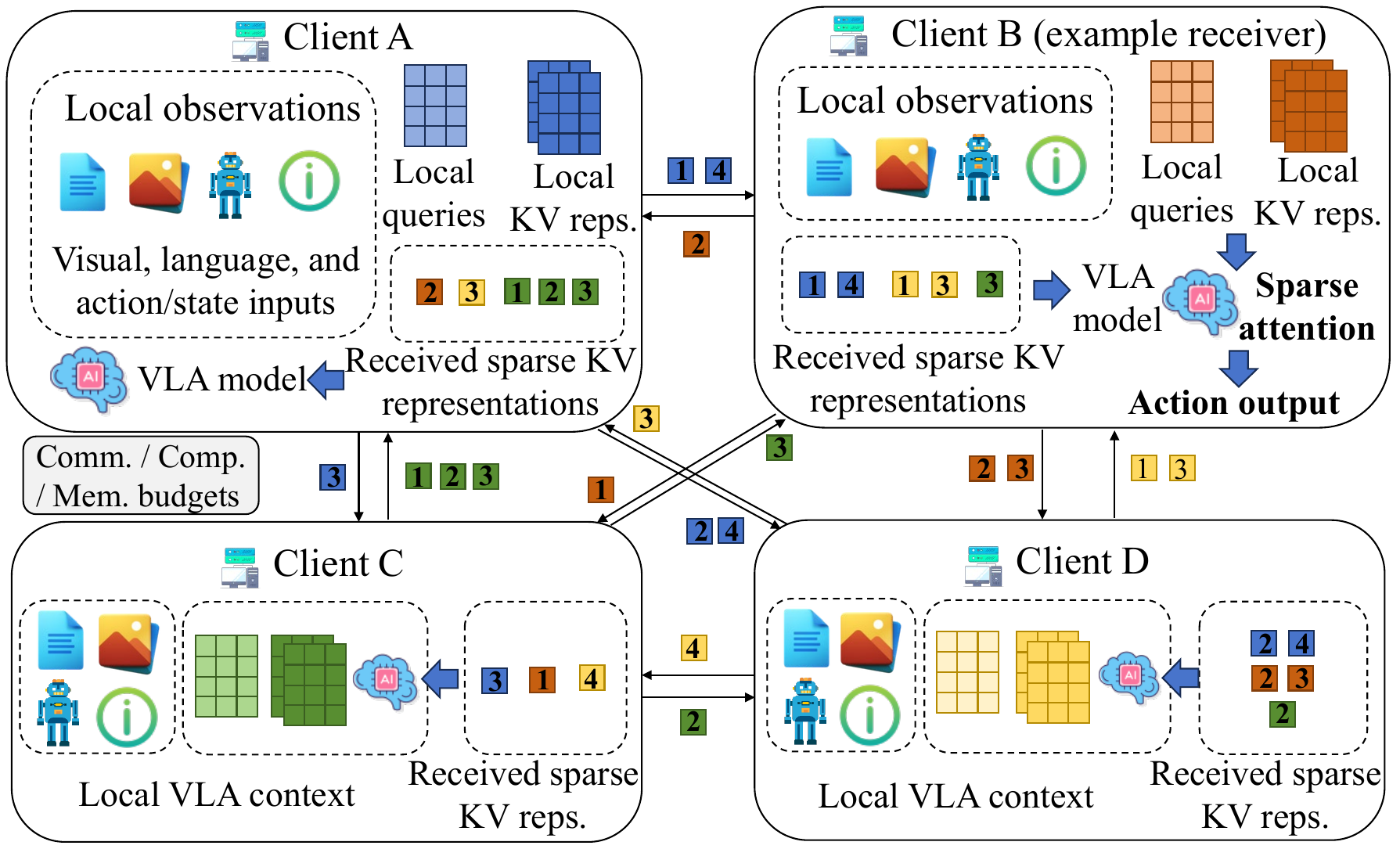} 
\caption{Illustration of resource-aware sparse cross-client KV exchange for distributed VLA inference. Each client keeps local observations and local KV representations, while only selected cross-client KV representations are exchanged over distributed network links. Client B is highlighted as an example receiver, which performs sparse attention using local queries, local KV representations, and received sparse cross-client KV representations. Each numbered block denotes a token-level KV representation pair, and selected blocks are concatenated along the token dimension to form the receiver-specific sparse KV matrices. The sparse KV exchange process is receiver-dependent and constrained by heterogeneous resource budgets.} 
\label{fig:frame_comparison} 
\end{figure}

\vspace{-1.5mm}
We consider a distributed VLA inference system with multiple clients, denoted by $\mathcal{N}=\{1,2,\ldots,N\}$, as illustrated in Fig.~\ref{fig:frame_comparison}. Each client observes a partial view of the environment and keeps its local multimodal information without uploading raw observations to a central server. The local input of client $i$ is denoted by $\mathcal{X}_i = \{\mathcal{X}_i^{v}, \mathcal{X}_i^{l}, \mathcal{X}_i^{a}\}$, where $\mathcal{X}_i^{v}$, $\mathcal{X}_i^{l}$, and $\mathcal{X}_i^{a}$ represent visual, language, and action/state information, respectively. The cross-client connection at the $t$-th KV exchange round is modeled by a directed graph $\mathcal{G}^t=(\mathcal{N},\mathcal{E}^t)$. An edge $(i,j)\in\mathcal{E}^t$ with $i\neq j$ indicates that client $i$ can transmit selected KV representations to receiver client $j$ at round $t$. The graph is directed because the demand for cross-client context can be asymmetric across clients. For example, in a vehicle-road collaboration scenario, a vehicle may require visual context from a roadside unit, while the roadside unit may not require the vehicle's observations to the same extent.

\vspace{-3mm}
\subsection{Local Token and KV Representations}
\vspace{-1.5mm}
After tokenization and embedding, $\mathcal{X}_i$ is mapped to the local hidden representation $X_i \in \mathbb{R}^{L_i \times d}$, where $L_i$ is the number of local tokens and $d$ is the hidden dimension. The concatenation of all client representations is denoted by $X=[X_1;X_2;\cdots;X_N]\in\mathbb{R}^{L\times d}$, where $L=\sum_{i=1}^{N} L_i$. At the $t$-th KV exchange round, client $i$ maintains local hidden representations $X_i^t$. The corresponding query, key, and value matrices are 
\vspace{-2.5mm} 
\begin{equation} Q_i^t = X_i^t W_Q, \quad K_i^t = X_i^t W_K, \quad V_i^t = X_i^t W_V, 
\vspace{-2mm} 
\label{eq:qkv_projection} 
\end{equation} 
where $W_Q$, $W_K$, and $W_V$ are projection matrices. For the $k$-th local token of client $i$, $K_{i,k}^t$ and $V_{i,k}^t$ denote the corresponding key and value vectors. Each token-level KV representation pair $(K_{i,k}^t,V_{i,k}^t)$ can be selected for cross-client exchange.

\subsection{Cross-Client Sparse Attention Process}
Let $\mathcal{L}_i=\{1,2,\ldots,L_i\}$ denote the local token index set of client $i$. For each directed client pair $(i,j)$, $\mathcal{S}_{i\rightarrow j}^t \subseteq \mathcal{L}_i$ denotes the subset of token indices selected from sender client $i$ and transmitted to receiver client $j$ at round $t$. The local KV matrices of each client are always available to itself and are not subject to communication constraints. The received cross-client token set of client $j$ is 
\vspace{-1.5mm} 
\begin{equation} \mathcal{S}_{j,\mathrm{rem}}^t = \{(i,k): (i,j)\in\mathcal{E}^t,\; i\neq j,\; k\in \mathcal{S}_{i\rightarrow j}^t\}, 
\vspace{-1.5mm} 
\label{eq:received_remote_token_set} 
\end{equation} 
where $(i,k)$ identifies the $k$-th local token of sender client $i$. The complete token set available to receiver client $j$ is 
\vspace{-1.5mm} 
\begin{equation} \mathcal{S}_j^t = \{(j,k): k\in\mathcal{L}_j\} \cup \mathcal{S}_{j,\mathrm{rem}}^t. \vspace{-1.5mm} 
\label{eq:complete_sparse_token_set}
\end{equation} 
The receiver-specific sparse KV matrices are constructed by concatenating the selected KV vectors along the token dimension as follows: 
\vspace{-1.5mm} 
\begin{align} 
K_j^{\mathrm{sp},t} &= \mathrm{Concat} \left( \{K_{i,k}^t: (i,k)\in\mathcal{S}_j^t\} \right), \nonumber\\ V_j^{\mathrm{sp},t} &= \mathrm{Concat} \left( \{V_{i,k}^t: (i,k)\in\mathcal{S}_j^t\} \right), 
\vspace{-2mm} \label{eq:sparse_kv_matrices} 
\end{align} 
where each key vector is aligned with its corresponding value vector under a fixed ordering. As illustrated by Client B in Fig.~\ref{fig:frame_comparison}, the sparse attention output of receiver client $j$ is 
\vspace{-1.5mm} 
\begin{equation} 
O_j^{\mathrm{sp},t} \!\!=\! \mathrm{Attn}\! \left( Q_j^t, K_j^{\mathrm{sp},t}, V_j^{\mathrm{sp},t} \right) \!=\! \mathrm{Softmax} \!\! \left( \! \frac{Q_j^t (K_j^{\mathrm{sp},t})^\top}{\sqrt{d}} \!\right) \!\! V_j^{\mathrm{sp},t}\!. 
\vspace{-1.5mm} 
\label{eq:sparse_attention_output} 
\end{equation} 
Here, the sparse token set is receiver-specific. Even for the same sender client $i$, the transmitted token subsets can differ across receiver clients, i.e., $\mathcal{S}_{i\rightarrow j}^t \neq \mathcal{S}_{i\rightarrow r}^t$, $j\neq r$. This design allows each receiver client to keep its local KV representations while selectively incorporating cross-client KV representations relevant to its own inference context. The sparse attention method does not modify the internal Transformer computation of each client. It only replaces full cross-client KV exchange with receiver-specific sparse KV exchange.

\section{Sparse KV Selection Problem for Distributed VLA Inference}\label{system}
\vspace{-1mm}
This section formulates the resource-aware sparse KV selection problem. We first model the communication, computation, and memory costs induced by sparse KV exchange, and then formulate the resource-constrained optimization problem.

\subsection{Communication, Computation, and Memory Models}
\vspace{-0.5mm}
The communication capability between two clients is abstracted by a pairwise KV exchange budget constraint~\cite{11369909}. Let $B_{i,j}^t$ denote the maximum KV communication budget from client $i$ to client $j$ at round $t$. If client $i$ selects $\mathcal{S}_{i\rightarrow j}^t$ for receiver client $j$, the communication cost is 
\vspace{-1.5mm} 
\begin{equation} C_{i,j}^{\mathrm{comm},t} = |\mathcal{S}_{i\rightarrow j}^t| d_{\mathrm{KV}}, 
\vspace{-1.5mm} 
\end{equation} 
where $d_{\mathrm{KV}}$ denotes the communication size of a token-level KV representation pair. The pairwise communication budget constraint is 
\vspace{-1.5mm} 
\begin{equation} |\mathcal{S}_{i\rightarrow j}^t| d_{\mathrm{KV}} \leq B_{i,j}^t, \quad \forall (i,j)\in\mathcal{E}^t,\; i\neq j. 
\vspace{-1.5mm} 
\label{eq:pairwise_comm_constraint} 
\end{equation} 
The total communication constraint at round $t$ is 
\vspace{-1.5mm} 
\begin{equation} \sum_{(i,j)\in\mathcal{E}^t,\; i\neq j} |\mathcal{S}_{i\rightarrow j}^t| d_{\mathrm{KV}} \leq B^t, \vspace{-1.5mm} 
\label{eq:global_comm_constraint} 
\end{equation} 
where $B^t$ limits the overall KV exchange overhead. For receiver client $j$, the number of received cross-client KV representations is $|\mathcal{S}_{j,\mathrm{rem}}^t| = \sum_{i:(i,j)\in\mathcal{E}^t,\; i\neq j} |\mathcal{S}_{i\rightarrow j}^t|$. Since each local token also corresponds to one local KV representation, the total number of KV representations used by client $j$ is $|\mathcal{S}_j^t|=L_j+|\mathcal{S}_{j,\mathrm{rem}}^t|$. The dominant computation cost comes from the query-key dot product and attention-value aggregation~\cite{ICLR2024_98ed250b}. Since $Q_j^t\in\mathbb{R}^{L_j\times d}$ attends to $|\mathcal{S}_j^t|$ KV representations, the receiver-side attention cost is 
\vspace{-1.5mm} 
\begin{equation} 
C_j^{\mathrm{comp},t} = \kappa L_j |\mathcal{S}_j^t| d, 
\vspace{-1.5mm} 
\end{equation} 
where $\kappa$ absorbs the constant-factor overhead of softmax normalization, sparse indexing, and hardware execution. The computation budget constraint is 
\vspace{-1.5mm} 
\begin{equation} 
\kappa L_j |\mathcal{S}_j^t| d \leq C_j^t, \quad \forall j\in\mathcal{N}, 
\vspace{-1.5mm} 
\label{eq:comp_constraint} 
\end{equation} 
where $C_j^t$ denotes the available computation budget. The memory cost comes from caching the received KV representations~\cite{li2025a,NEURIPS2024_fd070571}. The KV cache cost at client $j$ is 
\vspace{-1.5mm} 
\begin{equation} C_j^{\mathrm{mem},t} = |\mathcal{S}_{j,\mathrm{rem}}^t| d_{\mathrm{KV}}. 
\vspace{-1.5mm} 
\end{equation} 
The memory budget constraint is 
\vspace{-1.5mm} 
\begin{equation} 
|\mathcal{S}_{j,\mathrm{rem}}^t| d_{\mathrm{KV}} \leq M_j^t, \quad \forall j\in\mathcal{N}, 
\vspace{-1.5mm} 
\label{eq:mem_constraint} 
\end{equation} 
where $M_j^t$ denotes the available KV cache budget of client $j$. These models capture system-level heterogeneity through $B^t$, $B_{i,j}^t$, $C_j^t$, and $M_j^t$. 

\subsection{Problem Formulation}
\vspace{-1mm}
The purpose of sparse cross-client KV exchange is to prune receiver-irrelevant KV representations from full cross-client exchange under resource constraints. Since FedVLA selects a receiver-specific subset from the full KV candidate space, its approximation quality can be measured by comparing the resulting sparse attention output with the full attention output. Thus, full attention serves as an oracle reference for quantifying the distortion caused by sparse KV exchange. Under full cross-client KV exchange, each client can construct the global KV matrices as $K^t=[K_1^t;K_2^t;\cdots;K_N^t]$ and $V^t=[V_1^t;V_2^t;\cdots;V_N^t]$. The corresponding full attention output of receiver client $j$ is given by
\vspace{-1.5mm} 
\begin{equation} 
O_j^{\mathrm{full},t} = \mathrm{Attn}(Q_j^t,K^t,V^t) = \mathrm{Softmax} \left( \frac{Q_j^t (K^t)^\top}{\sqrt{d}} \right) V^t.
\label{eq:full_fed_attention} 
\end{equation} 

On this basis, the objective of FedVLA is to make $O_j^{\mathrm{sp},t}$ close to $O_j^{\mathrm{full},t}$ while satisfying communication, computation, and memory constraints. Hence, the sparse KV selection problem is formulated as follows:
\vspace{-2mm} 
\begin{subequations} 
\begin{align} 
\mathbf{P1:}\quad & \min_{\{\mathcal{S}_{i\rightarrow j}^t\}} \quad \sum_{j=1}^{N} \left\| O_j^{\mathrm{full},t} - O_j^{\mathrm{sp},t} \right\|_F^2 \\ \mathrm{s.t.} &\quad \sum_{(i,j)\in\mathcal{E}^t,\; i\neq j} |\mathcal{S}_{i\rightarrow j}^t|d_{\mathrm{KV}} \leq B^t, \label{eq:p1_global_comm_constraint} \\ &\quad |\mathcal{S}_{i\rightarrow j}^t|d_{\mathrm{KV}} \leq B_{i,j}^t, \quad \forall (i,j)\in\mathcal{E}^t,\; i\neq j, \label{eq:p1_pairwise_comm_constraint} \\ &\quad \kappa L_j |\mathcal{S}_j^t| d \leq C_j^t, \quad \forall j\in\mathcal{N}, \label{eq:p1_comp_constraint} \\ &\quad |\mathcal{S}_{j,\mathrm{rem}}^t|d_{\mathrm{KV}} \leq M_j^t, \quad \forall j\in\mathcal{N}, \label{eq:p1_mem_constraint} \\ &\quad \mathcal{S}_{i\rightarrow j}^t\subseteq \mathcal{L}_i, \quad \forall (i,j)\in\mathcal{E}^t,\; i\neq j. 
\label{eq:p1_selection_constraint} 
\vspace{-2mm} 
\end{align} 
\end{subequations} 
where $\|\cdot\|_F$ denotes the Frobenius norm. Constraint~\eqref{eq:p1_global_comm_constraint} limits the total communication overhead. Constraint~\eqref{eq:p1_pairwise_comm_constraint} gives the pairwise KV exchange budget. Constraint~\eqref{eq:p1_comp_constraint} bounds receiver-side sparse attention computation. Constraint~\eqref{eq:p1_mem_constraint} ensures that received KV representations satisfy the memory budget. Constraint~\eqref{eq:p1_selection_constraint} defines the feasible selection set. 

Problem $\mathbf{P1}$ captures the trade-off between attention output fidelity and system efficiency. Specifically, selecting more cross-client KV representations improves the approximation to full attention, but increases communication, computation, and KV cache consumption. Aggressive pruning reduces overhead but may remove task-critical visual, language, or action-related representations. 

Directly solving $\mathbf{P1}$ is challenging because the optimization variables are combinatorial and the objective depends on $O_j^{\mathrm{full},t}$, which requires full cross-client KV exchange and is expensive under resource-limited distributed VLA inference in real scenarios. To address this, Section~\ref{fedvla} derives an attention approximation error bound and develops a resource-aware sparse KV selection mechanism.

\section{FedVLA: Resource-Aware Distributed Sparse Attention Design}\label{fedvla}
\begin{figure}[t!]
    \centering    \includegraphics[width=\columnwidth]{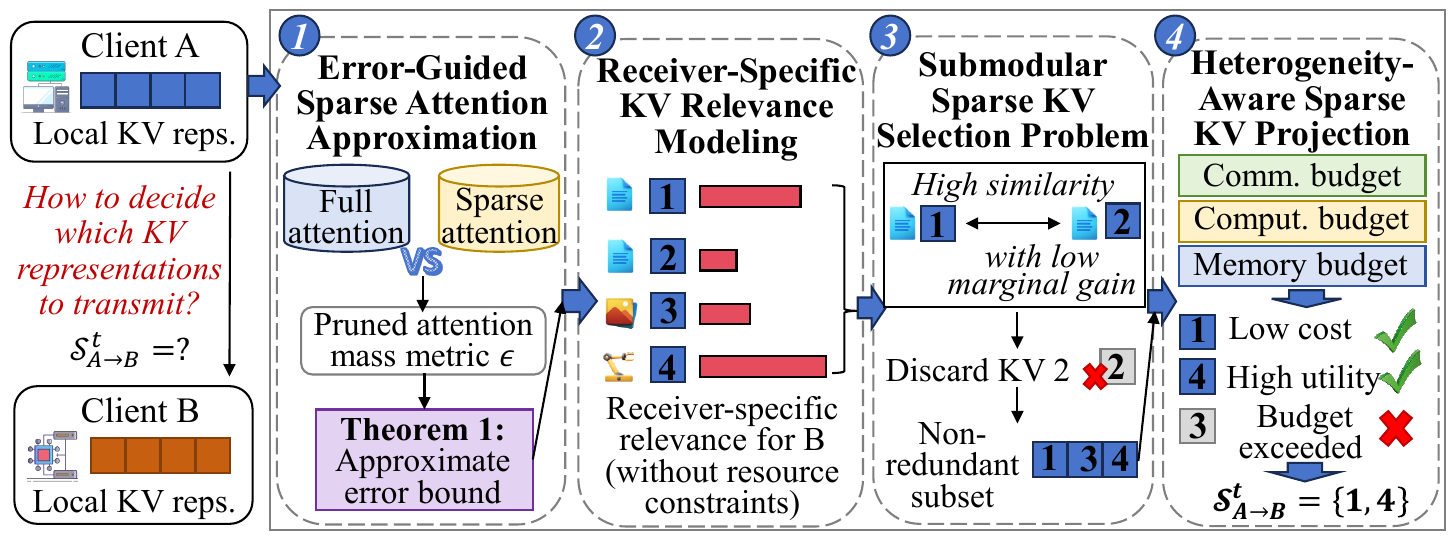}
    \caption{Illustration of the FedVLA design, exemplified by sparse KV representation selection from Client A to Client B in Fig.~\ref{fig:frame_comparison}. FedVLA links sparse attention error to receiver-specific relevance modeling, uses submodular utility to account for redundancy, and applies a heterogeneity-aware projection algorithm to obtain feasible receiver-specific KV exchange decisions under communication, computation, and memory constraints.}
    \label{fig:fedvla_pipeline}
\end{figure}

Based on the sparse cross-client KV representation exchange process, FedVLA determines which token-level KV representations should be transmitted from each sender client to each receiver client in each exchange round. To this end, we first analyze how sparse KV exchange affects the attention output and derive an approximation error bound. This bound motivates receiver-specific KV relevance modeling, where attention-derived relevance scores indicate which cross-client KV representations are more useful for each receiver client. Based on these relevance scores, the original sparse attention error minimization problem is transformed into a submodular surrogate utility maximization problem that accounts for redundancy among candidate KV representations. Finally, a heterogeneity-aware sparse KV projection algorithm is developed to obtain receiver-specific KV exchange decisions under heterogeneous resource constraints.
Fig.~\ref{fig:fedvla_pipeline} illustrates the FedVLA design using the example of sparse KV representation selection from Client A to Client B in Fig.~\ref{fig:frame_comparison}.

\subsection{Error-Guided Sparse Attention Approximation}\label{error}
To decide which KV representations should be transmitted, we analyze how sparse KV exchange affects the attention output. This subsection studies the approximation error between full attention and sparse attention, and derives an upper bound determined by the attention mass of KV representations that are not transmitted to the receiver.

For simplicity, we omit the KV exchange round index $t$ in this subsection and use $\mathcal{S}_j$ to denote the complete sparse set $\mathcal{S}_j^t$ defined in \eqref{eq:complete_sparse_token_set}. Let $\mathcal{F}_j$ denote the client-token index set corresponding to the full reference KV matrices in \eqref{eq:full_fed_attention}, including both local tokens and cross-client tokens. Then, we have $\mathcal{S}_j\subseteq\mathcal{F}_j$. For the $u$-th query index of receiver client $j$, the full attention output can be expressed as follows:
\vspace{-2mm}
\begin{equation}
    o_{j,u}^{\mathrm{full}}
    =
    \sum_{\ell\in\mathcal{F}_j}p_{u,\ell}v_{\ell},
    \vspace{-2mm}
    \label{eq:full_query_output}
\end{equation}
where each index $\ell$ corresponds to a client-token pair $(i,k)$, $v_{\ell}$ denotes the associated value representation, and
\vspace{-2mm}
\begin{equation}
    p_{u,\ell}
    =
    \frac{
        \exp(q_{j,u}^{\top}k_{\ell}/\sqrt{d})
    }{
        \sum_{r\in\mathcal{F}_j}
        \exp(q_{j,u}^{\top}k_r/\sqrt{d})
    }
    \vspace{-2mm}
    \label{eq:full_attention_prob}
\end{equation}
is the attention weight computed over the full set $\mathcal{F}_j$.

Under sparse KV exchange, receiver client $j$ only uses the KV representations indexed by $\mathcal{S}_j$. Thus, the sparse attention output is
\vspace{-2mm}
\begin{equation}
    o_{j,u}^{\mathrm{sp}}
    =
    \sum_{\ell\in \mathcal{S}_j}\widetilde{p}_{u,\ell}v_{\ell},
    \vspace{-2mm}
    \label{eq:sparse_query_output}
\end{equation}
where the attention weights are renormalized over the selected sparse set, i.e.,
\vspace{-2mm}
\begin{equation}
    \widetilde{p}_{u,\ell}
    =
    \frac{p_{u,\ell}}
    {\sum_{r\in \mathcal{S}_j}p_{u,r}},
    \quad \ell\in \mathcal{S}_j.
    \vspace{-2mm}
    \label{eq:sparse_attention_prob}
\end{equation}

The sparse attention output differs from the full attention output because some KV representations are not transmitted to the receiver and the attention weights over the selected set are renormalized. On this basis, we define the pruned attention mass as follows:
\vspace{-2mm}
\begin{equation}
    \epsilon_{j,u}(\mathcal{S}_j)
    =
    \sum_{\ell\in\mathcal{F}_j\setminus \mathcal{S}_j}p_{u,\ell}.
    \vspace{-2mm}
    \label{eq:pruned_attention_mass}
\end{equation}
A smaller $\epsilon_{j,u}(\mathcal{S}_j)$ means that the KV representations not transmitted to receiver client $j$ receive less attention from its query representation $q_{j,u}$ under full attention. This metric quantifies the receiver-specific attention relevance lost by sparse KV exchange and provides the basis for the following error bound.

\begin{theorem}\label{thm:sparse_attention_error}
Suppose that the value vectors are bounded by
\vspace{-2mm}
\begin{equation}
    \|v_{\ell}\|_2\leq V_{\max},
    \quad \forall \ell\in\mathcal{F}_j.
    \vspace{-2mm}
\end{equation}
For any receiver client $j$ and query index $u$, the sparse attention approximation error satisfies
\vspace{-2mm}
\begin{equation}
    \left\|
        o_{j,u}^{\mathrm{full}}
        -
        o_{j,u}^{\mathrm{sp}}
    \right\|_2
    \leq
    2V_{\max}\epsilon_{j,u}(\mathcal{S}_j).
    \vspace{-2mm}
    \label{eq:single_query_error_bound}
\end{equation}
Consequently, the receiver-level Frobenius error satisfies
\vspace{-2mm}
\begin{equation}
    \left\|
        O_j^{\mathrm{full}}
        -
        O_j^{\mathrm{sp}}
    \right\|_F
    \leq
    2V_{\max}
    \left(
        \sum_{u=1}^{L_j}
        \epsilon_{j,u}^{2}(\mathcal{S}_j)
    \right)^{1/2}.
    \vspace{-2mm}
    \label{eq:frobenius_error_bound}
\end{equation}
\end{theorem}

\begin{proof}
The result follows by decomposing the full attention output into transmitted and non-transmitted KV contributions and bounding the renormalization distortion caused by sparse attention. The detailed proof is given in Appendix~\ref{app:proof_theorem1}.
\end{proof}

Theorem~\ref{thm:sparse_attention_error} illustrates that the sparse attention error is controlled by the pruned attention mass. Therefore, sparse KV exchange should favor KV representations that receive large receiver-specific attention weights. This observation motivates the receiver-specific relevance modeling and the submodular utility construction in the following subsections.

\subsection{Receiver-Specific KV Relevance Modeling}
The above error bound indicates that the approximation error increases when KV representations with large attention weights are not transmitted to the receiver client. Therefore, sparse KV selection should favor candidate KV representations that are strongly attended by receiver-side queries. As illustrated in Fig.~\ref{fig:fedvla_pipeline}, this subsection models such receiver-specific relevance and provides the basis for the subsequent submodular utility formulation. 

For the $k$-th token from sender client $i$ with respect to receiver client $j$, let $p_{u,(i,k)}^{t}$ denote the ideal attention weight between the query representation $q_{j,u}^{t}$ of receiver client $j$ and the key representation $K_{i,k}^{t}$ of token $k$ from sender client $i$ in round $t$. According to \eqref{eq:frobenius_error_bound}, KV representations with larger ideal attention weights $p_{u,(i,k)}^t$ should be favored. This motivates the use of an estimated relevance score $\rho_{u,(i,k)}^t$ for practical sparse KV selection. 

Moreover, the sparse attention error can also affect the final action output of VLA inference. Let $g_j(\cdot)$ denote the action-generation mapping of receiver client $j$, which maps the attention output to an action distribution. Then, let $\pi_j^{\mathrm{full},t}=g_j(O_j^{\mathrm{full},t})$ and $\pi_j^{\mathrm{sp},t}=g_j(O_j^{\mathrm{sp},t})$ denote the action distributions under full and sparse KV exchange, respectively.
\begin{lemma}\label{lem:action_fidelity}
If the action-generation mapping $g_j(\cdot)$ is $L_g$-Lipschitz continuous, i.e.,
\vspace{-2mm}
\begin{equation}
    \|g_j(O)-g_j(O')\|_1
    \leq
    L_g\|O-O'\|_F,
    \vspace{-2mm}
\end{equation}
then the action distribution distortion under sparse KV exchange is bounded by
\vspace{-2mm}
\begin{equation}
    \left\|
        \pi_j^{\mathrm{full},t}
        -
        \pi_j^{\mathrm{sp},t}
    \right\|_1
    \leq
    2L_gV_{\max}
    \left(
        \sum_{u=1}^{L_j}
        \epsilon_{j,u}^{2}(\mathcal{S}_j^t)
    \right)^{1/2}.
    \vspace{-2mm}
    \label{eq:action_fidelity_bound}
\end{equation}
\end{lemma}

\begin{proof}
The result follows by combining the Lipschitz continuity of the action-generation mapping with the attention approximation bound in Theorem~\ref{thm:sparse_attention_error}. The detailed proof is given in Appendix~\ref{app:proof_lemma1}.
\end{proof}

Lemma~\ref{lem:action_fidelity} shows that attention approximation errors can propagate to the final action distribution. Therefore, in addition to general attention relevance over all receiver-side queries, sparse KV selection should further emphasize KV representations related to action or state information. We use $\mathcal{Q}_j^{a}$ to denote the set of action- or state-related query indices at $j$. 

The relevance score $\rho_{u,(i,k)}^t$ is receiver-specific because it is estimated with respect to the query representations of receiver client $j$. Thus, the same KV representation from sender client $i$ can have different relevance to different receiver clients. This property enables receiver-specific sparse KV exchange, where a sender client transmits different KV representations to different receiver clients according to their relevance. In the next subsection, these relevance scores and the action/state query set $\mathcal{Q}_j^a$ are incorporated into a submodular surrogate utility for sparse KV representation selection.

\subsection{Submodular Sparse KV Selection Problem}
The previous subsections provide an error-guided principle for evaluating candidate KV representations, but the original problem $\mathbf{P1}$ remains difficult to solve directly because it depends on the full attention output and involves combinatorial token selection. As illustrated in Fig.~\ref{fig:fedvla_pipeline}, this subsection transforms $\mathbf{P1}$ into a tractable surrogate utility maximization problem under the same resource constraints.

Specifically, Theorem~\ref{thm:sparse_attention_error} suggests that transmitting KV representations with large receiver-specific attention weights can reduce the sparse attention approximation error. This motivates a surrogate utility based on the receiver-specific relevance retained by the sparse KV set. Meanwhile, different tokens may provide redundant information, such as neighboring visual tokens corresponding to the same object or region~\cite{rao2021dynamicvit}. We therefore introduce a concave utility function to capture diminishing returns in sparse KV selection.

Consider receiver client $j$ in round $t$. Let $\mathcal{F}_j^t$ and $\mathcal{S}_j^t$ denote the full and sparse KV sets available to receiver client $j$, respectively. Each element $\ell\in\mathcal{F}_j^t$ denotes a client-token pair $\ell=(i,k)$, and let $\rho_{u,\ell}^t$ denote the nonnegative receiver-specific relevance score between the $u$-th query representation of receiver client $j$ and the KV representation indexed by $\ell$. When the full-attention weights are available, $\rho_{u,\ell}^t=p_{u,\ell}^t$; otherwise, $\rho_{u,\ell}^t$ denotes an estimated receiver-specific relevance score. We define the receiver-side utility as follows \cite{bilmes2022submodularity}:
\vspace{-2mm}
\begin{equation}
F_j(\mathcal{S}_j^t)
=
\sum_{u=1}^{L_j}
\phi
\left(
    \sum_{\ell\in \mathcal{S}_j^t}
    \rho_{u,\ell}^{t}
\right)
+
\gamma
\sum_{u\in\mathcal{Q}_j^{a}}
\phi
\left(
    \sum_{\ell\in \mathcal{S}_j^t}
    \rho_{u,\ell}^{t}
\right),
\vspace{-2mm}
\label{eq:receiver_utility}
\end{equation}
where the first term measures the receiver-specific relevance retained by the selected KV set, and the second term gives additional emphasis to query indices associated with action or state information. The function $\phi(\cdot)$ is non-decreasing and concave, such as $\phi(x)=\log(1+x)$. The concavity of $\phi(\cdot)$ captures diminishing returns, where additional KV representations yield smaller marginal utility for receiver-side queries that are already well covered. Since local tokens are always available, their contribution to $F_j(\mathcal{S}_j^t)$ is fixed, while the optimization mainly determines which cross-client KV representations should be added.

The system-level utility is then expressed as follows:
\vspace{-2mm}
\begin{equation}
    F(\mathcal{S}^t)
    =
    \sum_{j=1}^{N}F_j(\mathcal{S}_j^t),
    \vspace{-2mm}
    \label{eq:system_utility}
\end{equation}
where $\mathcal{S}^t=\{\mathcal{S}_{i\rightarrow j}^t:(i,j)\in\mathcal{E}^t,\; i\neq j\}$ denotes the overall sparse KV selection across all directed client pairs, and $\mathcal{S}_j^t$ is the complete sparse KV set induced by the selections received by client $j$.

\begin{lemma}\label{lem:submodular_utility}
If $\phi(\cdot)$ is non-decreasing and concave, $\rho_{u,\ell}^t\geq 0$, and $\gamma\geq 0$, then $F(\mathcal{S}^t)$ is a monotone submodular set function.
\end{lemma}

\begin{proof}
Monotonicity follows from the non-negativity of the relevance scores and the non-decreasing property of $\phi(\cdot)$. Submodularity follows from the diminishing increments of $\phi(\cdot)$. The detailed proof is given in Appendix~\ref{app:proof_lemma2}.
\end{proof}

Based on this utility, sparse KV selection is transformed into a constrained submodular maximization problem as follows:
\vspace{-2mm}
\begin{equation}
\begin{aligned}
    \mathbf{P2:}\quad
    \max_{\mathcal{S}^t}
    &\quad
    F(\mathcal{S}^t)
    \\
    \mathrm{s.t.}
    &\quad
    \eqref{eq:p1_global_comm_constraint},
    \eqref{eq:p1_pairwise_comm_constraint},
    \eqref{eq:p1_comp_constraint},
    \eqref{eq:p1_mem_constraint},
    \eqref{eq:p1_selection_constraint}.
\end{aligned}
\vspace{-2mm}
\label{eq:p2_problem}
\end{equation}
where the decision variable $\mathcal{S}^t$ is the same sparse KV selection variable as in $\mathbf{P1}$. The difference is that $\mathbf{P2}$ replaces the original sparse attention error objective with the submodular surrogate utility in~\eqref{eq:system_utility}, while keeping the same constraints. 

$\mathbf{P2}$ jointly captures receiver-side relevance heterogeneity and system-level resource heterogeneity. The utility favors receiver-specific KV representations that retain large relevance and support action- or state-related inference, while the constraints enforce heterogeneous resource budgets.

\subsection{Heterogeneity-Aware Sparse KV Projection Algorithm}
$\mathbf{P2}$ transforms the original sparse attention error minimization problem into a monotone submodular utility maximization problem. This structure motivates a resource-aware marginal-utility projection procedure for sparse KV selection. Since different links and receiver clients may have different communication, computation, and memory budgets, FedVLA iteratively selects feasible exchange candidates with the largest marginal utility per unit resource cost, as illustrated in Fig.~\ref{fig:fedvla_pipeline}.

Specifically, FedVLA obtains or estimates the relevance scores $\{\rho_{u,\ell}^t\}$ for candidate KV representations before sparse KV selection. These scores approximate the ideal attention-based relevance motivated by Theorem~\ref{thm:sparse_attention_error}, without requiring full KV exchange. In practice, they can be obtained from lightweight key sketches or historical attention statistics. The estimated relevance scores can be normalized over the candidate KV set for each receiver-side query, making them comparable across different receivers and exchange rounds. The overhead of relevance estimation can be included in the communication budget or treated as a lightweight probing cost.

We define each candidate item as $e=(i,k,j)$, which represents transmitting the KV representation of token $k$ from sender client $i$ to receiver client $j$. Thus, the candidate set in round $t$ can be expressed as $\mathcal{U}^t
    =
    \{(i,k,j):(i,j)\in\mathcal{E}^t,\ i\neq j,\ k\in\mathcal{L}_i\}$.
For notational convenience, we equivalently view $\mathcal{S}^t$ as the set of selected candidate items induced by $\{\mathcal{S}_{i\rightarrow j}^t\}$. Given the current sparse selection $\mathcal{S}^t$, the marginal utility of candidate $e$ is defined as
\vspace{-2mm}
\begin{equation}
\Delta_e(\mathcal{S}^t)
=
F(\mathcal{S}^t\cup\{e\})-F(\mathcal{S}^t).
\label{eq:marginal_gain}
\vspace{-2mm}
\end{equation}
Here, for $e=(i,k,j)$, adding $e$ to $\mathcal{S}^t$ means adding token index $k$ to $\mathcal{S}_{i\rightarrow j}^t$ and adding the client-token pair $(i,k)$ to the sparse KV set of receiver client $j$.

The system cost of selecting candidate $e=(i,k,j)$ is
\vspace{-2mm}
\begin{equation}
c_e^t
=
\beta^t d_{\mathrm{KV}}
+
\alpha_{i,j}^t d_{\mathrm{KV}}
+
\eta_j^t \kappa L_j d
+
\xi_j^t d_{\mathrm{KV}},
\vspace{-2mm}
\label{eq:item_cost}
\end{equation}
where the four terms correspond to global communication cost, pairwise communication cost, receiver-side marginal computation cost, and receiver-side memory cost, respectively. The coefficients $\beta^t$, $\alpha_{i,j}^t$, $\eta_j^t$, and $\xi_j^t$ are non-negative scarcity weights that reflect the tightness of the corresponding resources. A larger weight means that consuming the associated resource is more costly under the current system condition. 

The resource-normalized marginal utility of candidate $e$ is defined as follows \cite{gu2023submodular}: 
\vspace{-2mm}
\begin{equation}
\Gamma_e(\mathcal{S}^t)
=
\frac{\Delta_e(\mathcal{S}^t)}{c_e^t}.
\vspace{-2mm}
\label{eq:selection_density}
\end{equation}

\begin{algorithm}[t] \caption{Heterogeneity-Aware Sparse KV Projection} \label{alg:fedvla} \begin{algorithmic}[1] 
\Require Candidate set $\mathcal{U}^t$, receiver-specific relevance scores $\{\rho_{u,\ell}^t\}$, resource budgets $B^t$, $\{B_{i,j}^t\}$, $\{C_j^t\}$, and $\{M_j^t\}$, scarcity weights $\beta^t$, $\{\alpha_{i,j}^t\}$, $\{\eta_j^t\}$, and $\{\xi_j^t\}$; 
\Ensure Sparse KV selection decisions $\{\mathcal{S}_{i\rightarrow j}^t\}$; \State Initialize $\mathcal{S}_{i\rightarrow j}^t\leftarrow\emptyset$ for all $(i,j)\in\mathcal{E}^t$, $i\neq j$; \State Initialize $\mathcal{S}^t\leftarrow\{\mathcal{S}_{i\rightarrow j}^t:(i,j)\in\mathcal{E}^t,\ i\neq j\}$; \State Initialize remaining budgets $\bar{B}^t\leftarrow B^t$, $\bar{B}_{i,j}^t\leftarrow B_{i,j}^t$, $\bar{C}_j^t\leftarrow C_j^t-\kappa L_j^2d$, and $\bar{M}_j^t\leftarrow M_j^t$; 
\While{$\mathcal{U}^t$ is not empty} \State Find feasible candidates $\mathcal{U}_{\mathrm{feas}}^t\subseteq\mathcal{U}^t$ under the remaining budgets; \If{$\mathcal{U}_{\mathrm{feas}}^t=\emptyset$} \State \textbf{break}; \EndIf \State Compute $\Gamma_e(\mathcal{S}^t)$ for each $e\in\mathcal{U}_{\mathrm{feas}}^t$; \State Select $e^\star=\arg\max_{e\in\mathcal{U}_{\mathrm{feas}}^t}\Gamma_e(\mathcal{S}^t)$; \State Let $e^\star=(i^\star,k^\star,j^\star)$; \State Update $\mathcal{S}_{i^\star\rightarrow j^\star}^t\leftarrow \mathcal{S}_{i^\star\rightarrow j^\star}^t\cup\{k^\star\}$ and update $\mathcal{S}^t$; \State Update $\bar{B}^t\leftarrow \bar{B}^t-d_{\mathrm{KV}}$, $\bar{B}_{i^\star,j^\star}^t\leftarrow \bar{B}_{i^\star,j^\star}^t-d_{\mathrm{KV}}$, $\bar{C}_{j^\star}^t\leftarrow \bar{C}_{j^\star}^t-\kappa L_{j^\star}d$, and $\bar{M}_{j^\star}^t\leftarrow \bar{M}_{j^\star}^t-d_{\mathrm{KV}}$; \State Remove $e^\star$ from $\mathcal{U}^t$; \EndWhile \State \Return $\{\mathcal{S}_{i\rightarrow j}^t\}$. \end{algorithmic} \end{algorithm}

Based on the above modeling, Algorithm~\ref{alg:fedvla} summarizes the heterogeneity-aware sparse KV projection procedure. FedVLA starts from empty sparse KV selection decisions and repeatedly evaluates feasible candidates. The initialization $\bar{C}_j^t\leftarrow C_j^t-\kappa L_j^2d$ excludes the local-attention cost, assuming $C_j^t\geq \kappa L_j^2d$. At each iteration, a candidate is feasible only if adding it to the current selection does not violate the remaining communication, computation, and memory budgets in $\mathbf{P2}$ (line 5). Among all feasible candidates, FedVLA selects the candidate with the largest resource-normalized marginal utility (lines 9-10), updates the corresponding sparse KV representation set and remaining resource budgets (lines 12-13), and removes the selected candidate from the candidate set (line 14). This process continues until no feasible candidate can be further added. After sparse KV representation selection, each sender client transmits only the selected KV representations to the corresponding receiver clients. Receiver client $j$ constructs its receiver-specific sparse KV matrices $K_j^{\mathrm{sp},t}$ and $V_j^{\mathrm{sp},t}$, and computes $O_j^{\mathrm{sp},t}
=
\mathrm{Attn}
\left(
Q_j^t,
K_j^{\mathrm{sp},t},
V_j^{\mathrm{sp},t}
\right)$.

\subsection{Complexity Analysis}
Under full cross-client KV exchange, receiver client $j$ attends to all KV representations from all clients, leading to a computation complexity of $\mathcal{O}(L_jLd)$, where $L=\sum_{i=1}^{N}L_i$. In FedVLA, receiver client $j$ only attends to its local KV representations and selected cross-client KV representations, leading to a computation complexity of
$\mathcal{O}\!\left(L_j\left(L_j+\sum_{i:(i,j)\in\mathcal{E}^t,i\neq j}|\mathcal{S}_{i\rightarrow j}^t|\right)d\right)$.
Therefore, FedVLA reduces receiver-side attention computation when only a sparse subset of cross-client KV representations is selected.
The communication cost of FedVLA is
$\mathcal{O}\!\left(\sum_{(i,j)\in\mathcal{E}^t,i\neq j}|\mathcal{S}_{i\rightarrow j}^t|d_{\mathrm{KV}}\right)$,
whereas full KV exchange requires
$\mathcal{O}\!\left(\sum_{(i,j)\in\mathcal{E}^t,i\neq j}L_i d_{\mathrm{KV}}\right)$.
The projection procedure requires at most $\mathcal{O}(|\mathcal{U}^t|^2)$ candidate evaluations in one KV exchange round, where
$|\mathcal{U}^t|=\sum_{(i,j)\in\mathcal{E}^t,i\neq j}L_i$.
Overall, FedVLA reduces communication and receiver-side attention computation by constructing receiver-specific sparse KV exchange patterns under heterogeneous resource constraints.

\section{Performance Evaluation}\label{simulation}
\subsection{Experimental Settings}
We evaluate FedVLA using OpenVLA-7B~\cite{pmlr-v270-kim25c}, an open-source VLA model that maps visual observations and language instructions to robot actions. Experiments are conducted on the LIBERO testing suites~\cite{NEURIPS2023_8c3c6668}, including Spatial, Object, Goal, and Long, which cover spatial reasoning, object manipulation, goal-conditioned execution, and long-horizon tasks. For task-level evaluation, we follow the LIBERO setup used by OpenVLA~\cite{pmlr-v270-kim25c}, with 10 tasks and 50 initial states per task, i.e., 500 rollouts per suite and method.

The distributed inference system is implemented on NVIDIA GeForce RTX 4090 GPU servers, with $2$--$20$ clients in each experiment. To emulate heterogeneous local observations, we partition the 256 OpenVLA visual patch tokens across clients and treat their corresponding KV representations as exchangeable cross-client candidates, while language and action/state-related representations are kept local. The OpenVLA hidden dimension is 4096 with 32 attention heads. To model resource-constrained environments, link bandwidth is sampled from $\{5,20,80\}$ Mbps. The total KV communication budget is set to $0.50\times$ full exchange, and the per-link budget has mean $0.70\times$ the corresponding full-exchange link demand. Receiver-side computation and KV-cache budgets are both set to $0.65\times$ full exchange on average. We vary communication from 5 to 50 MB/action and memory from 0.5 to 4.0 MB/client. The scarcity weights in \eqref{eq:item_cost} are set inversely proportional to the remaining resource budgets.

\subsection{Experimental Results}
\vspace{-1mm}
\subsubsection{Performance of Inference Task Success Rate}
We first evaluate whether sparse cross-client KV exchange can preserve the closed-loop task feasibility of VLA inference. We compare FedVLA with four baselines: (i) Full KV Exchange, where each receiver attends to all cross-client KV representations; (ii) Uniform Top-K, which uniformly selects cross-client KV representations under the same budget; (iii) Receiver-agnostic Top-K, which selects important sender-side KV representations and sends the same subset to all receivers; and (iv) Relevance Top-K, which selects KV representations according to receiver-specific relevance scores without redundancy-aware utility or resource-aware projection.

\vspace{-3mm}
\begin{table}[ht]
\centering
\caption{Task success rate (\%) on LIBERO suites under 8 clients.}
\vspace{-2mm}
\label{tab:libero_success_rate}
\footnotesize
\setlength{\tabcolsep}{3.5pt}
\begin{tabular}{lccccc}
\toprule
Method  & Spatial & Object & Goal & Long & Avg. \\
\midrule
Full KV Exchange & 83.4 & 87.6 & 77.2 & 49.4 & 74.4 \\
Uniform Top-K & 82.6 & 87.2 & 77.0 & 50.0 & 74.2 \\
Receiver-agnostic Top-K & 84.8 & 88.4 & 76.0 & 49.4 & 74.7 \\
Relevance Top-K & 84.0 & 86.2 & 77.2 & 52.8 & 75.1 \\
Proposed FedVLA & 84.0 & 87.6 & 76.6 & 52.0 & 75.1 \\
\bottomrule
\end{tabular}
\end{table}

\vspace{-2mm}
Table~\ref{tab:libero_success_rate} demonstrates that sparse KV exchange can preserve closed-loop VLA task performance close to full KV exchange. FedVLA reaches an average success rate of 75.1\%, comparable to Relevance Top-K at 75.1\% and Full KV Exchange at 74.4\%, and higher than Uniform Top-K at 74.2\% and Receiver-agnostic Top-K at 74.7\%. This confirms the feasibility of sparse cross-client KV exchange for closed-loop VLA inference. FedVLA performs well because it preserves receiver-relevant cross-client visual KV representations instead of uniformly allocating the budget or sending the same sender-side representations to all receivers. Across LIBERO suites, Spatial and Object achieve success rates above 82\%, while Long tasks are around 50\% due to accumulated perception and action errors over long horizons. Nevertheless, FedVLA maintains task performance comparable to full KV exchange across task categories.

\subsubsection{Performance of Attention Output Error and System Cost} In the following comparisons, we further include two recent KV compression baselines: SAGE-KV~\cite{wang2025llms}, which keeps tokens with high self-attention importance, and LaProx~\cite{mai2026reformulating}, which removes tokens with small output impact. These baselines represent cache-oriented sparse KV compression methods and help examine whether methods designed for local KV efficiency can directly support distributed VLA inference.

\begin{figure*}[t]
  \centering
  \setlength{\tabcolsep}{1pt}
  \renewcommand{\arraystretch}{0.88}

  \begin{tabular}{cccc}
    \subfloat[All-query output error vs. clients]{%
      \includegraphics[width=0.242\textwidth]{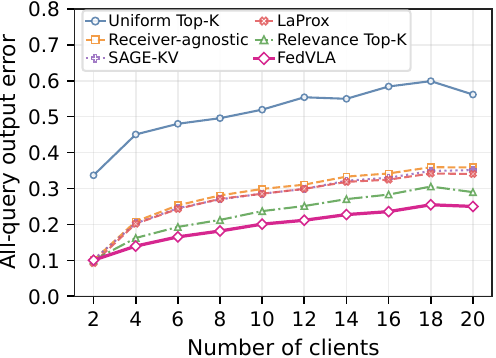}
      \label{fig:all-query-error}
    } &
    \subfloat[Action-query output error vs. clients]{%
      \includegraphics[width=0.242\textwidth]{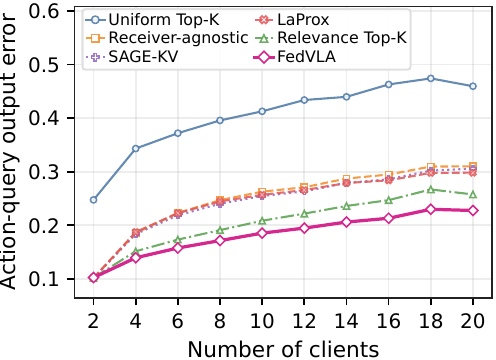}
      \label{fig:action-query-error}
    } &
    \subfloat[Error across LIBERO suites]{%
      \includegraphics[width=0.242\textwidth]{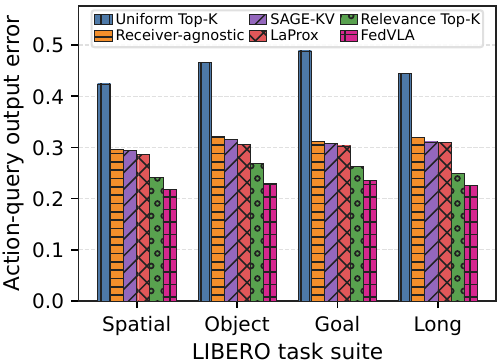}
      \label{fig:suite-error}
    } &
    \subfloat[Inference latency vs. clients]{%
      \includegraphics[width=0.242\textwidth]{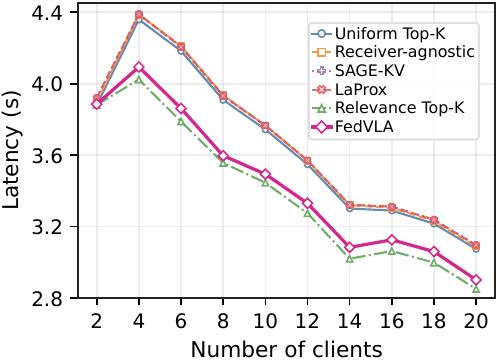}
      \label{fig:latency-clients}
    } \\[-2mm]
    \subfloat[Latency breakdown vs. clients]{%
      \includegraphics[width=0.242\textwidth]{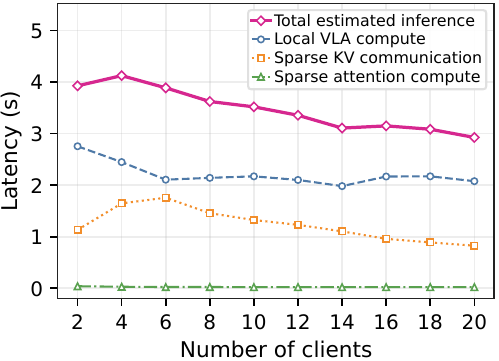}
      \label{fig:latency-breakdown}
    } &
    \subfloat[Normalized resource cost vs. clients]{%
      \includegraphics[width=0.242\textwidth]{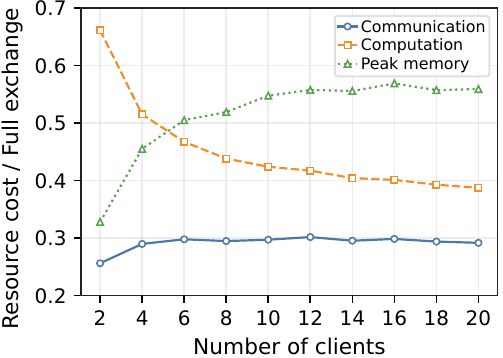}
      \label{fig:resource-cost}
    } &
    \subfloat[Error vs. communication budget]{%
      \includegraphics[width=0.242\textwidth]{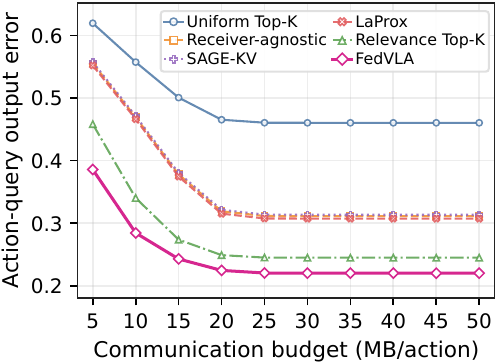}
      \label{fig:comm-budget}
    } &
    \subfloat[Error vs. memory budget]{%
      \includegraphics[width=0.242\textwidth]{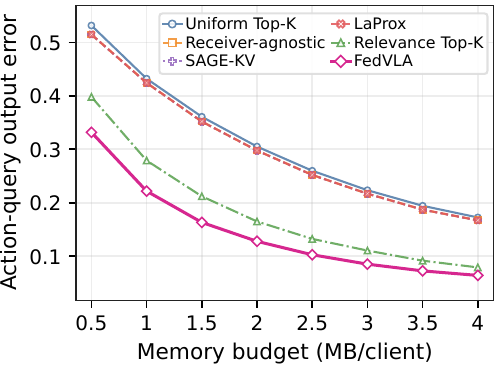}
      \label{fig:memory-budget}
    }
  \end{tabular}

  \caption{Performance comparison of FedVLA and baselines under heterogeneous distributed VLA inference.}
  \label{fig:fedvla-main-eight}
\end{figure*}

We first evaluate attention output error, which directly corresponds to the objective of $\mathbf{P1}$ in preserving the full attention output under sparse KV exchange. Fig.~\ref{fig:all-query-error} and Fig.~\ref{fig:action-query-error} compare the attention output error between sparse KV exchange methods and Full KV Exchange. The all-query output error reflects overall attention output preservation, while the action-query output error focuses on query indices directly related to robot actions. FedVLA achieves the lowest error in both cases, and its lower action-query output error is consistent with the action/state emphasis term in~\eqref{eq:receiver_utility}, which gives additional weight to action/state-related query indices $\mathcal{Q}_j^a$ during sparse KV selection. At 20 clients, FedVLA reduces all-query output error by 13.7\% over Relevance Top-K, 28.8\% over SAGE-KV, 26.5\% over LaProx, and 55.5\% over Uniform Top-K. For action-query output error, the reductions are 11.6\%, 25.5\%, 23.6\%, and 50.4\%, respectively. These results show that receiver-specific and resource-aware selection better preserves task-relevant attention outputs than uniform, sender-side, or cache-oriented selection.

Fig.~\ref{fig:suite-error} evaluates whether the attention output advantage generalizes across LIBERO task suites. FedVLA reduces the average action-query output error by 11.2\% over Relevance Top-K, 26.0\% over SAGE-KV, 24.6\% over LaProx, and 50.1\% over Uniform Top-K. The gain remains consistent across Spatial, Object, Goal, and Long, suggesting that FedVLA is not tuned to a single task type. This supports the key intuition that distributed VLA inference requires receiver-specific cross-client context, since different clients may need different visual KV representations even under the same global instruction.

Figs.~\ref{fig:latency-clients}--\ref{fig:resource-cost} illustrate the system-level effect of FedVLA. In Fig.~\ref{fig:latency-clients}, FedVLA achieves lower latency than Uniform Top-K, Receiver-agnostic Top-K, SAGE-KV, and LaProx, with a 5.6\%--6.3\% reduction at 20 clients, because it avoids transmitting and attending to weakly relevant cross-client KV representations. Relevance Top-K is slightly faster but has higher attention output error, indicating a less favorable quality-efficiency trade-off. In Fig.~\ref{fig:latency-breakdown}, local VLA computation dominates latency, while sparse KV communication and sparse attention remain controlled. In Fig.~\ref{fig:resource-cost}, FedVLA uses only 29.1\% communication, 38.7\% computation, and 55.9\% peak memory relative to full exchange at 20 clients, showing that it reduces KV-exchange overhead across multiple dimensions.

To evaluate adaptability in heterogeneous environments, Fig.~\ref{fig:comm-budget} and Fig.~\ref{fig:memory-budget} illustrate performance under different communication and memory budgets. At the 5 MB/action communication budget, FedVLA reduces action-query output error by 15.8\% over Relevance Top-K, about 30\% over SAGE-KV and LaProx, and 37.7\% over Uniform Top-K. At the 0.5 MB/client memory budget, the corresponding reductions are 16.6\%, about 35.5\%, and 37.6\%, respectively. As resource budgets increase, all methods improve, but FedVLA consistently maintains the lowest error by allocating resources to receiver-relevant sparse KV representations rather than globally important or uniformly selected ones. This demonstrates the benefit of jointly considering receiver-specific relevance and resource feasibility.

\vspace{-3mm}
\begin{table}[ht]
\centering
\caption{Ablation study of FedVLA design components.}
\vspace{-2mm}
\label{tab:fedvla_ablation}
\footnotesize
\setlength{\tabcolsep}{3pt}
\resizebox{\columnwidth}{!}{%
\begin{tabular}{lcccc}
\toprule
Method & Action Err. & KV Latency (s) & Comm. (\%) & Comp. (\%) \\
\midrule
FedVLA & 0.2900 & 0.185 & 27.2 & 34.5 \\
w/o receiver-specific relevance & 0.3634 & 0.212 & 40.2 & 43.6 \\
w/o action/state emphasis & 0.5894 & 0.221 & 46.0 & 67.3 \\
w/o redundancy-aware utility & 0.3673 & 0.180 & 27.7 & 33.3 \\
w/o resource-aware projection & 0.4877 & 0.249 & 51.0 & 85.3 \\
\bottomrule
\end{tabular}%
}
\end{table}

\subsubsection{Ablation Study} Table~\ref{tab:fedvla_ablation} presents the ablation study of FedVLA, where KV latency includes sparse KV exchange and sparse attention latency, and resource costs are normalized by full KV exchange. Removing receiver-specific relevance increases the action-query output error from 0.2900 to 0.3634, confirming the need for receiver-dependent KV selection. Removing action/state emphasis causes the largest error increase to 0.5894, showing the importance of action-related queries. Removing redundancy-aware utility increases the error to 0.3673 under similar resource costs, indicating the impact of redundant KV selections. Removing resource-aware projection mainly increases KV latency and resource costs. These results show that FedVLA benefits from the joint design of receiver-specific relevance modeling, action/state emphasis, redundancy-aware utility, and resource-aware projection.

\section{Related Work}\label{related}
\textbf{Distributed VLA inference.}
Recent studies have explored resource-efficient distributed inference for VLA models. Some works characterize VLA inference bottlenecks or design compact VLA models for resource-constrained execution~\cite{vishwanathan2026characterizing,deng2026edgefm,wen2025tinyvla}. RoboECC~\cite{zheng2026roboecc} studies model-hardware-aware collaborative inference, while RAPID~\cite{zheng2026rapid} introduces redundancy-aware and compatibility-aware partitioned inference. Related VLM studies, such as CoVSpec~\cite{jia2026covspec}, reduce collaborative inference overhead through speculative decoding and visual-token reduction, while other methods explore progressive semantic transmission and token pruning~\cite{hsu2026progressive,ji-etal-2025-specvlm}. However, these works focus on model partitioning or token reduction, without addressing receiver-specific sparse cross-client KV exchange under heterogeneous resource constraints.

\textbf{KV-efficient inference acceleration.}
Efficient distributed VLA inference also requires reducing the cost of exchanging, storing, and attending to KV representations. Recent methods study KV cache compression, eviction, quantization, and budget allocation for efficient Transformer inference~\cite{luohe2024keep,li2025a,NEURIPS2024_fd070571,wang2025llms,wang-etal-2026-hqekv,zandieh2026turboquant}. LaProx~\cite{mai2026reformulating} formulates KV eviction as output-aware approximation, while RocketKV~\cite{behnam2025rocketkv} and CompressKV~\cite{lin2026compresskv} improve KV-cache efficiency through sparse attention and semantic-guided compression. Visual-token reduction methods further reduce multimodal inference cost~\cite{ji-etal-2025-specvlm,Li_2026_CVPR}, and KVComm~\cite{shi2026kvcomm} reduces communication overhead through selective KV exchange. However, these methods optimize local cache retention, sender-side token importance, or single-model inference efficiency, leaving receiver-specific sparse KV exchange for distributed VLA inference under heterogeneous resource constraints unexplored.

\section{Conclusions}\label{conclusion}
This paper has introduced FedVLA, a resource-aware sparse attention method for VLA inference over distributed networks. FedVLA replaces full cross-client KV exchange with receiver-specific sparse KV representation exchange, while jointly considering receiver-specific KV relevance and heterogeneous resource constraints. Specifically, we have derived an attention approximation error bound, constructed a redundancy-aware submodular utility, and developed a heterogeneity-aware sparse KV projection algorithm to obtain resource-feasible KV exchange decisions. Experiments with OpenVLA on LIBERO have demonstrated that FedVLA preserved closed-loop task success while reducing attention output error, latency, and resource overhead compared with sparse KV exchange baselines.

\appendices

\section{Proof of Theorem~\ref{thm:sparse_attention_error}}
\label{app:proof_theorem1}

\begin{proof}
For a fixed query index $u$ of receiver client $j$, the full attention output can be decomposed as follows:
\vspace{-1mm}
\begin{equation}
    o_{j,u}^{\mathrm{full}}
    =
    \sum_{\ell\in \mathcal{S}_j}p_{u,\ell}v_\ell
    +
    \sum_{\ell\in\mathcal{F}_j\setminus\mathcal{S}_j}p_{u,\ell}v_\ell .
    \vspace{-1mm}
\end{equation}
Since
\vspace{-1mm}
\begin{equation}
    \sum_{\ell\in \mathcal{S}_j}p_{u,\ell}
    =
    1-\epsilon_{j,u}(\mathcal{S}_j),
    \vspace{-1mm}
\end{equation}
and $\mathcal{S}_j$ contains the local tokens of receiver client $j$, the selected set is non-empty. Since softmax attention weights are positive, we have
$0\leq \epsilon_{j,u}(\mathcal{S}_j)<1$.
Therefore, the sparse attention output is
\vspace{-1mm}
\begin{equation}
    o_{j,u}^{\mathrm{sp}}
    =
    \frac{
        \sum_{\ell\in \mathcal{S}_j}p_{u,\ell}v_\ell
    }{
        1-\epsilon_{j,u}(\mathcal{S}_j)
    } .
    \vspace{-1mm}
\end{equation}
Thus,
\vspace{-1mm}
\begin{align}
    o_{j,u}^{\mathrm{full}}-o_{j,u}^{\mathrm{sp}}
    &= \!
    \sum_{\ell\in\mathcal{F}_j\setminus\mathcal{S}_j}\!p_{u,\ell}v_\ell
    -
    \frac{\epsilon_{j,u}(\mathcal{S}_j)}
    {1-\epsilon_{j,u}(\mathcal{S}_j)}
    \sum_{\ell\in \mathcal{S}_j}p_{u,\ell}v_\ell .
    \vspace{-2mm}
\end{align}
Taking $\ell_2$ norm and applying the triangle inequality, we have
\vspace{-4mm}
\begin{align}
    \left\|
        o_{j,u}^{\mathrm{full}}
        \!-\!
        o_{j,u}^{\mathrm{sp}}
    \right\|_2 \!
    &\leq \! \!
    \left\|
        \sum_{\ell\in\mathcal{F}_j\setminus\mathcal{S}_j}\!p_{u,\ell}v_\ell
    \right\|_2
    \!\!\!+\!
    \frac{\epsilon_{j,u}(\mathcal{S}_j)}
    {1-\epsilon_{j,u}(\mathcal{S}_j)}
    \!\left\|
        \sum_{\ell\in \mathcal{S}_j}p_{u,\ell}v_\ell
    \right\|_2                                      \nonumber\\
    &\leq \!
    V_{\max}\epsilon_{j,u}(\mathcal{S}_j)
   \! + \!\!
    \frac{\epsilon_{j,u}(\mathcal{S}_j)}
    {1\!-\!\epsilon_{j,u}(\mathcal{S}_j)}
    V_{\max}\!\left(1\!-\!\epsilon_{j,u}(\mathcal{S}_j)\right)       \nonumber\\
    &= \!
    2V_{\max}\epsilon_{j,u}(\mathcal{S}_j),
    \vspace{-2.5mm}
\end{align}
where the second inequality follows from $\|v_\ell\|_2\leq V_{\max}$. Therefore, the single-query bound in \eqref{eq:single_query_error_bound} holds. The Frobenius bound follows by applying the single-query bound to all query indices of $j$ and summing the squared row-wise errors
\vspace{-1mm}
\begin{equation}
\left\|O_j^{\mathrm{full}}\!-\!O_j^{\mathrm{sp}}\!\right\|\!\!_F
\!=\!\!\!
\left(\!\sum_{u=1}^{L_j}\!
\left\|o_{j,u}^{\mathrm{full}}\!-\!o_{j,u}^{\mathrm{sp}}\right\|_2^2\!
\right)^{\!\!\!\!1/2}
\!\!\!\!\!\!\leq\!
2V\!_{\max}\!\!
\left(\!\sum_{u=1}^{L_j}\!\epsilon_{j,u}^2(\mathcal{S}_j)\!\right)^{\!\!\!\!1/2}\!\!\!.
\end{equation}
\vspace{-1mm}
\end{proof}

\vspace{-4mm}
\section{Proof of Lemma~\ref{lem:action_fidelity}}
\label{app:proof_lemma1}

\begin{proof}
By the Lipschitz continuity of the action-generation mapping $g_j(\cdot)$,
\vspace{-1mm}
\begin{equation}
\left\|\pi_j^{\mathrm{full},t}\!\!-\!\pi_j^{\mathrm{sp},t}\!\right\|_1\!
\!\!=\!\!
\left\|g_j(\!O_j^{\mathrm{full},t})\!\!-\!g_j(\!O_j^{\mathrm{sp},t})\!\right\|_1
\!\!\!\leq\!
L_g\!\!\left\|O_j^{\mathrm{full},t}\!\!\!-\!O_j^{\mathrm{sp},t}\right\|_{\!F} \!.
\end{equation}

Combining this with \eqref{eq:frobenius_error_bound}, we obtain
\vspace{-2mm}
\begin{equation}
    \left\|
        \pi_j^{\mathrm{full},t}
        -
        \pi_j^{\mathrm{sp},t}
    \right\|_1
    \leq
    2L_gV_{\max}
    \left(
        \sum_{u=1}^{L_j}
        \epsilon_{j,u}^2(\mathcal{S}_j^t)
    \right)^{1/2}.
    \vspace{-1mm}
\end{equation}
\vspace{-1mm}
\end{proof}

\vspace{-3mm}
\section{Proof of Lemma~\ref{lem:submodular_utility}}
\label{app:proof_lemma2}

\begin{proof}
For any two sparse selections $A\subseteq B\subseteq \mathcal{U}^t$, let $A_j$ and $B_j$ denote the sparse KV sets induced at receiver client $j$, respectively. Since $\rho_{u,\ell}^t\geq 0$, we have
\vspace{-1mm}
\begin{equation}
    \sum_{\ell\in A_j}\rho_{u,\ell}^t
    \leq
    \sum_{\ell\in B_j}\rho_{u,\ell}^t .
    \vspace{-1mm}
\end{equation}
Because $\phi(\cdot)$ is non-decreasing and $\gamma\geq 0$, this implies $F(A)\leq F(B)$, and hence $F(\cdot)$ is monotone.

We next prove submodularity. For any $A\subseteq B\subseteq \mathcal{U}^t$ and candidate $e=(i,k,j)\notin B$, define
\vspace{-1mm}
\begin{equation}
    \Delta_e(A)=F(A\cup\{e\})-F(A).
    \vspace{-1mm}
\end{equation}
The element $e$ only affects the sparse KV set of $j$. Let
\vspace{-1mm}
\begin{equation}
    a_u=\sum_{\ell\in A_j}\rho_{u,\ell}^t,
    \quad
    b_u=\sum_{\ell\in B_j}\rho_{u,\ell}^t .
    \vspace{-1mm}
\end{equation}
Since $A\subseteq B$, we have $a_u\leq b_u$. For each query index $u$, the marginal gain satisfies
\vspace{-1mm}
\begin{equation}
    \phi(a_u+\rho_{u,(i,k)}^t)-\phi(a_u)
    \geq
    \phi(b_u+\rho_{u,(i,k)}^t)-\phi(b_u),
    \vspace{-1mm}
\end{equation}
because $\phi(\cdot)$ is concave and thus has diminishing increments. Summing this inequality over all query indices and, with the non-negative weight $\gamma$, over the action- or state-related query indices gives $\Delta_e(A)\geq \Delta_e(B)$. Hence, $F(\cdot)$ is submodular.
\end{proof}

\clearpage

\ifCLASSOPTIONcaptionsoff
  \newpage
\fi

\bibliographystyle{IEEEtran}
\bibliography{mybib}

\end{document}